\documentclass[a4paper,twoside]{article}

\usepackage{epsfig}
\usepackage{subcaption}
\usepackage{calc}
\usepackage{amssymb}
\usepackage{amstext}
\usepackage{amsmath}
\usepackage{amsthm}
\usepackage{multicol}
\usepackage{natbib}
\usepackage[bottom]{footmisc}
\usepackage{algorithm2e}
\usepackage[hyphens]{url}
\usepackage{graphicx}
\usepackage{booktabs}
\usepackage[T1]{fontenc}
\usepackage[utf8]{inputenc}
\usepackage{color}
\usepackage{multirow}
\usepackage{balance}
\usepackage{SCITEPRESS}

\let\cite\citep
\selectfont

\author{\authorname{Federico Simonetta\sup{1}, J.J. Morgado-Vega\sup{1}, Esteban Feuerstein\sup{2}}
\affiliation{\sup{1}Gran Sasso Science Institute, L'Aquila, Italy\\ \sup{2}Instituto de Ciencias de la Computación, UBA-CONICET/Departamento de Computaci\'on, Universidad de Buenos Aires, Argentina}}

\title{Musical Concepts in the Latent Space of Symbolic Music LLMs}

\abstract{Pretrained symbolic-music models output embedding spaces whose geometry may reflect musically meaningful dimensions. We test this idea with an anchor-based projection method that builds a one-dimensional axis from a small set of labeled examples and predicts target values from positions along that axis. We compare handcrafted symbolic descriptors extracted with musif (which includes jSymbolic and music21 features) against global MIDI embeddings from the pretrained ARIA and CLaMP3 models. We evaluate four continuous axes: composition chronology, valence, arousal, and pitch. Model selection uses a grid search over anchor-selection rules, anchor cardinality, representation-space transformations, and projection variants, with validation based on Spearman correlation. On music LLM embeddings, our method improves rank recovery on most settings while typically selecting simpler pipelines and smaller anchor sets. On ASAP chronology, embeddings reach Spearman {\ChronASAPARIASpearmanMean} versus {\ChronASAPMusifSpearmanMean} for handcrafted descriptors. On VGMIDI, embeddings improve valence  to {\ValVGMIDIARIASpearmanMean}  compared with {\ValVGMIDIMusifSpearmanMean} and arousal to {\AroVGMIDIARIASpearmanMean} compared with {\AroVGMIDIMusifSpearmanMean}. On the controlled synthetic pitch set, where duration and velocity vary, the pitch ordering is recovered almost perfectly (Spearman {\PitchSynthARIASpearmanMean}). In other words, the embedding space already contains directions that 2 to 28 samples can expose with a simple linear readout. Across representations, both ARIA and CLaMP3 C2 embeddings outperform musif traditional features for predicting arousal/valence and music composition year. The source code is available at: \url{https://github.com/LaudareProject/music_llm_understanding}.}

\begin{document}

\newcommand{\ASAPUsedDataSize}{70}
\newcommand{\ASAPUsedGroupSize}{10}
\newcommand{\ASAPFilteredDataSize}{70}
\newcommand{\ASAPFilteredGroupSize}{10}

\newcommand{\EWLDUsedDataSize}{316}
\newcommand{\EWLDUsedGroupSize}{53}
\newcommand{\EWLDFilteredDataSize}{301}
\newcommand{\EWLDFilteredGroupSize}{51}

\newcommand{\MusicUsedDataSize}{60}
\newcommand{\MusicUsedGroupSize}{8}
\newcommand{\MusicFilteredDataSize}{60}
\newcommand{\MusicFilteredGroupSize}{8}

\newcommand{\ChronASAPMusifSpearmanMean}{0.72}
\newcommand{\ChronASAPMusifSpearmanCI}{0.20}
\newcommand{\ChronASAPMusifRtwoMean}{0.01}
\newcommand{\ChronASAPMusifRtwoCI}{0.29}
\newcommand{\ChronASAPMusifLOneMean}{35.34}
\newcommand{\ChronASAPMusifLOneCI}{9.01}

\newcommand{\ChronASAPARIASpearmanMean}{0.93}
\newcommand{\ChronASAPARIASpearmanCI}{0.01}
\newcommand{\ChronASAPARIARtwoMean}{0.56}
\newcommand{\ChronASAPARIARtwoCI}{0.38}
\newcommand{\ChronASAPARIALOneMean}{23.81}
\newcommand{\ChronASAPARIALOneCI}{7.29}

\newcommand{\ChronASAPClampSpearmanMean}{0.92}
\newcommand{\ChronASAPClampSpearmanCI}{0.04}
\newcommand{\ChronASAPClampRtwoMean}{0.74}
\newcommand{\ChronASAPClampRtwoCI}{0.07}
\newcommand{\ChronASAPClampLOneMean}{19.08}
\newcommand{\ChronASAPClampLOneCI}{5.20}

\newcommand{\ChronEWLDMusifSpearmanMean}{0.25}
\newcommand{\ChronEWLDMusifSpearmanCI}{0.14}
\newcommand{\ChronEWLDMusifRtwoMean}{-0.37}
\newcommand{\ChronEWLDMusifRtwoCI}{0.16}
\newcommand{\ChronEWLDMusifLOneMean}{11.92}
\newcommand{\ChronEWLDMusifLOneCI}{0.80}

\newcommand{\ChronEWLDARIASpearmanMean}{0.35}
\newcommand{\ChronEWLDARIASpearmanCI}{0.11}
\newcommand{\ChronEWLDARIARtwoMean}{0.06}
\newcommand{\ChronEWLDARIARtwoCI}{0.08}
\newcommand{\ChronEWLDARIALOneMean}{9.73}
\newcommand{\ChronEWLDARIALOneCI}{0.67}

\newcommand{\ChronEWLDClampSpearmanMean}{0.37}
\newcommand{\ChronEWLDClampSpearmanCI}{0.10}
\newcommand{\ChronEWLDClampRtwoMean}{0.12}
\newcommand{\ChronEWLDClampRtwoCI}{0.09}
\newcommand{\ChronEWLDClampLOneMean}{9.25}
\newcommand{\ChronEWLDClampLOneCI}{1.00}

\newcommand{\ChronMusicMusifSpearmanMean}{0.84}
\newcommand{\ChronMusicMusifSpearmanCI}{0.03}
\newcommand{\ChronMusicMusifRtwoMean}{-0.90}
\newcommand{\ChronMusicMusifRtwoCI}{2.71}
\newcommand{\ChronMusicMusifLOneMean}{70.55}
\newcommand{\ChronMusicMusifLOneCI}{19.43}

\newcommand{\ChronMusicARIASpearmanMean}{0.88}
\newcommand{\ChronMusicARIASpearmanCI}{0.03}
\newcommand{\ChronMusicARIARtwoMean}{0.50}
\newcommand{\ChronMusicARIARtwoCI}{0.30}
\newcommand{\ChronMusicARIALOneMean}{49.46}
\newcommand{\ChronMusicARIALOneCI}{9.25}

\newcommand{\ChronMusicClampSpearmanMean}{0.80}
\newcommand{\ChronMusicClampSpearmanCI}{0.10}
\newcommand{\ChronMusicClampRtwoMean}{-0.81}
\newcommand{\ChronMusicClampRtwoCI}{2.98}
\newcommand{\ChronMusicClampLOneMean}{53.39}
\newcommand{\ChronMusicClampLOneCI}{18.98}

\newcommand{\ValVGMIDIMusifSpearmanMean}{0.50}
\newcommand{\ValVGMIDIMusifSpearmanCI}{0.11}
\newcommand{\ValVGMIDIMusifRtwoMean}{0.18}
\newcommand{\ValVGMIDIMusifRtwoCI}{0.10}
\newcommand{\ValVGMIDIMusifLOneMean}{0.17}
\newcommand{\ValVGMIDIMusifLOneCI}{0.01}

\newcommand{\ValVGMIDIARIASpearmanMean}{0.76}
\newcommand{\ValVGMIDIARIASpearmanCI}{0.03}
\newcommand{\ValVGMIDIARIARtwoMean}{0.40}
\newcommand{\ValVGMIDIARIARtwoCI}{0.05}
\newcommand{\ValVGMIDIARIALOneMean}{0.14}
\newcommand{\ValVGMIDIARIALOneCI}{0.01}

\newcommand{\ValVGMIDIClampSpearmanMean}{0.76}
\newcommand{\ValVGMIDIClampSpearmanCI}{0.03}
\newcommand{\ValVGMIDIClampRtwoMean}{0.50}
\newcommand{\ValVGMIDIClampRtwoCI}{0.02}
\newcommand{\ValVGMIDIClampLOneMean}{0.12}
\newcommand{\ValVGMIDIClampLOneCI}{0.01}

\newcommand{\AroVGMIDIMusifSpearmanMean}{0.60}
\newcommand{\AroVGMIDIMusifSpearmanCI}{0.07}
\newcommand{\AroVGMIDIMusifRtwoMean}{-0.28}
\newcommand{\AroVGMIDIMusifRtwoCI}{0.94}
\newcommand{\AroVGMIDIMusifLOneMean}{0.19}
\newcommand{\AroVGMIDIMusifLOneCI}{0.02}

\newcommand{\AroVGMIDIARIASpearmanMean}{0.76}
\newcommand{\AroVGMIDIARIASpearmanCI}{0.07}
\newcommand{\AroVGMIDIARIARtwoMean}{0.50}
\newcommand{\AroVGMIDIARIARtwoCI}{0.05}
\newcommand{\AroVGMIDIARIALOneMean}{0.14}
\newcommand{\AroVGMIDIARIALOneCI}{0.01}

\newcommand{\AroVGMIDIClampSpearmanMean}{0.73}
\newcommand{\AroVGMIDIClampSpearmanCI}{0.08}
\newcommand{\AroVGMIDIClampRtwoMean}{0.53}
\newcommand{\AroVGMIDIClampRtwoCI}{0.09}
\newcommand{\AroVGMIDIClampLOneMean}{0.14}
\newcommand{\AroVGMIDIClampLOneCI}{0.02}

\newcommand{\PitchSynthMusifSpearmanMean}{1.00}
\newcommand{\PitchSynthMusifSpearmanCI}{0.00}
\newcommand{\PitchSynthMusifRtwoMean}{1.00}
\newcommand{\PitchSynthMusifRtwoCI}{0.00}
\newcommand{\PitchSynthMusifLOneMean}{0.33}
\newcommand{\PitchSynthMusifLOneCI}{0.08}

\newcommand{\PitchSynthARIASpearmanMean}{0.96}
\newcommand{\PitchSynthARIASpearmanCI}{0.01}
\newcommand{\PitchSynthARIARtwoMean}{0.90}
\newcommand{\PitchSynthARIARtwoCI}{0.02}
\newcommand{\PitchSynthARIALOneMean}{6.08}
\newcommand{\PitchSynthARIALOneCI}{0.78}

\newcommand{\PitchSynthClampSpearmanMean}{0.94}
\newcommand{\PitchSynthClampSpearmanCI}{0.01}
\newcommand{\PitchSynthClampRtwoMean}{0.87}
\newcommand{\PitchSynthClampRtwoCI}{0.02}
\newcommand{\PitchSynthClampLOneMean}{7.02}
\newcommand{\PitchSynthClampLOneCI}{0.39}

\newcommand{\MeanCI}[2]{#1 $\pm$ #2}

\onecolumn
\maketitle

\section{\uppercase{Introduction}}\label{sec:introduction}


Large Language Models (LLMs) have reshaped how we think about intelligence, knowledge, and language processing in computational systems. A central line of recent research studies the so-called \textit{emergent abilities} of LLMs, i.e., abilities that become apparent only at larger scales~\cite{wei2022emergent}. In particular, language models have been shown to encode linear representations of time and space 
across internal hidden states, which can be extracted via linear probes trained to map activations directly to ground-truth coordinates~\cite{gurnee2023language}. More recent work suggests that some of these internal representations are inherently multidimensional, conforming complex structures like circles in the activation vector of the internal layers~\cite{DBLP:conf/iclr/EngelsMLGT25}. 

Learning representation spaces is especially relevant for Music Information Retrieval (MIR), where learned representations are expected to capture not only semantic similarity, but also musically meaningful dimensions such as style, period, genre, instrumentation, mood, and cultural context. Classical MIR research has long emphasized the importance of robust feature spaces for organizing, retrieving, and interpreting musical content, both for the physical level (e.g. audio recordings) and the symbolic level (e.g. music scores and MIDI performances)~\cite{simonetta2025stylebaseda,schedl2014music}. Recent work has explored LLM representation learning in music, leading foundation models for the audio and symbolic levels, as well as for multimodal data~\cite{ma2024foundation,zhang2023symbolic,bradshaw2025scaling}.
These developments motivate a simple but important question: to what extent do modern embedding spaces encode dimensions related to musical concepts? 

In this paper, we investigate whether embedding spaces of state-of-the-art symbolic music LLMs can reveal signals relevant to music through a simple projection-based methodology that operates only on model outputs. Unlike probing approaches~\cite{gurnee2023language, DBLP:conf/iclr/EngelsMLGT25}, our method does not require access to internal activations, model weights, or auxiliary training. Instead, it analyzes the geometry of embeddings directly, making it suitable for black-box settings and API-accessible models. In summary, this paper contributes to the community as follows:



\begin{enumerate}
    \item It provides the first investigation of LLM latent space geometries in the music symbolic domain, including ARIA and CLaMP3 C2~\cite{bradshaw2025scaling,wu2025clamp}.
    \item It shows a novel lightweight, few-shot learning framework that extends linear regression with other linear transformations achieving state-of-art performances and using only few carefully chosen examples for training.
    \item It shows that ARIA~\cite{bradshaw2025scaling} and CLaMP3 C2~\cite{wu2025clamp} embeddings are usable for music computing research alongside traditional feature-extraction methodologies, provided that the model was trained on a repertoire similar enough to the one under study.
\end{enumerate}


\section{\uppercase{Related Work}}\label{sec:related-work}

\paragraph*{Geometric structure and projection-based analysis in embedding spaces.}

Vector representations have long been central to natural language processing. For temporal information,
recent work has shown that LLMs can learn linear temporal and spatial representations, some of them better understood as multidimensional and partially superposed~\cite{gurnee2023language,DBLP:conf/iclr/EngelsMLGT25,feuerstein2026recoveringtemporalgeographicsignals}. 

\paragraph*{Representation learning in MIR.}
In MIR, representations have progressively shifted from handcrafted descriptors~\cite{schedl2014music,simonetta2023optimizing} to learned audio, symbolic, and multimodal encodings that connect musical content with metadata and language~\cite{simonetta2025stylebaseda,ma2024foundation,zhang2023symbolic}.

\section{Method}\label{sec:method}

\begin{figure*}[tbp]
    \centering
    \includegraphics[width=0.96\textwidth]{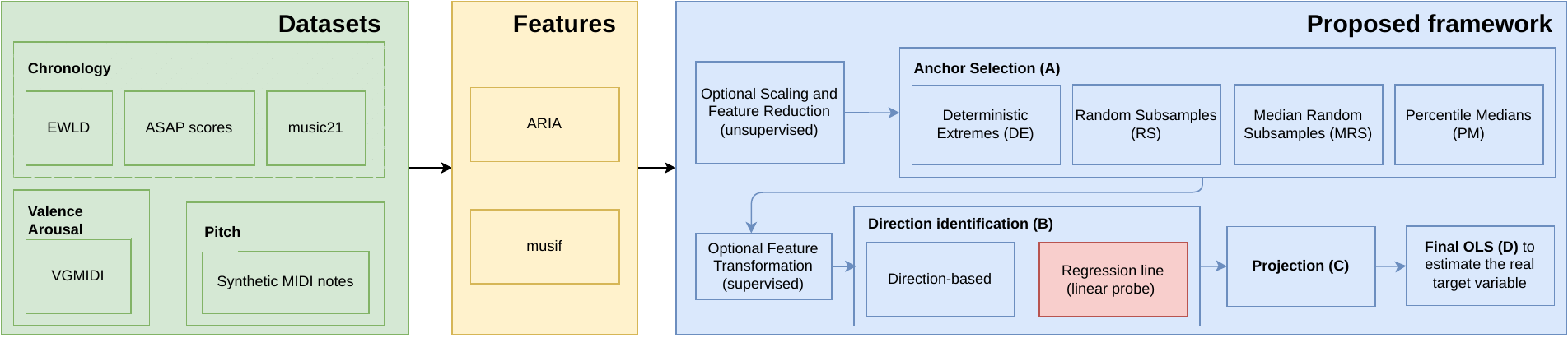}
    \caption{Overall flow of the proposed experiments. Multiple datasets, each for different tasks, are used across different feature representations and used as input for the proposed framework. Letters (A), (B), (C), and (D) refer to Fig.~\ref{fig:overall}. The regression line method highlighted in red produces a transformation equivalent to a standard linear probe. The final OLS is a separate linear step needed for L1 and $R^2$ metrics.}
    \label{fig:flow}
\end{figure*}

The proposed method consists in defining target axes in the latent space and projecting items onto them. Depending on the MIR task, such dimensions may correspond to chronology, geography, style, genre, or other latent musical factors. After projecting items, we perform a final linear mapping using Ordinary Least Squares (OLS) from this one-dimensional projection to the target one-dimensional space that we want to infer, e.g. time, valence, arousal. Optionally, the latent space can be transformed in order to improve the anchor selection algorithm. A diagram resuming all datasets, tasks, feature representations, and detailing the proposed framewrok is shown in Fig.~\ref{fig:flow}.

\subsection{Tasks, representations, and datasets}
We compared symbolic music representations. As baseline method, we replaced LLM embeddings with handcrafted statistical features extracted with musif~\cite{simonetta2023optimizing},
\footnote{We used the code version presented at ISMIR 2023, available at \url{https://codeberg.org/00sapo/musif}} 
 combining custom descriptors with ones from jSymbolic~\cite{mckay2018jsymbolic} and music21~\cite{cuthbert2010music21}. Example features include the distribution of melodic and harmonic intervals, the number of measures, key signatures, duration of notes, and other statistical descriptors of the melody, harmony, counterpoint, and orchestration that are relevant for the analysis of Renaissance, Classical, and operatic music repertoires. The experiments with LLM embedding used global MIDI embeddings from two state of the art embedding models for symbolic music, the ARIA model~\cite{bradshaw2025scaling} and the CLaMP3 C2 embeddings~\cite{wu2025clamp}. We evaluated these representations on four continuous axes: MIDI pitch, valence, arousal, and composer chronology.

Composer chronology was studied on three corpora, keeping only composers with at least 4 pieces, and randomly sampling at most 8 pieces from each composer. All the files were first converted to MIDI and instruments were forced to piano, so that they were consistent with the ARIA model's prerequisites and mantained realiable comparability. The corpora used in our study were: ASAP~\cite{foscarin2020asap}, with {\ASAPFilteredDataSize} retained pieces from {\ASAPFilteredGroupSize} composers; EWLD~\cite{simonetta2018symbolic} with {\EWLDFilteredDataSize} retained pieces from {\EWLDFilteredGroupSize} composers after target-outlier removal; and the music21 corpus~\cite{cuthbert2011feature}, with {\MusicFilteredDataSize} retained pieces from {\MusicUsedGroupSize} composers after the same filtering step.  To the data available from each dataset, we added a label representing the approximative composition year of each music piece that we solely used as regression target and visualization. We extracted the composition or first-publication year from various web sources\footnote{\url{https://imslp.org/}, \url{https://www.wikipedia.org/}, \url{https://rism.info/}} for ASAP and music21, and SecondHandSongs\footnote{\url{https://secondhandsongs.com/}} for EWLD. For the cases of unknown date, we approximated it with the midpoint of the composer's death and birth. 

Valence and arousal were evaluated on VGMIDI~\cite{ferreira2021learning}, which contributed 200 pieces from 13 videogames, each evaluated by 30 human annotators using a web-based continuous valence-arousal annotation interface; we averaged the annotations across annotators and time for each song, obtaining two labels for each song, one for arousal and one for valence. Even in this case, the MIDI instrument was forced to piano to make the experiments comparable with the ARIA embedding model.

MIDI pitch was studied on artificially generated data, consisting of Standard MIDI Files (SMF), each containing one note at different pitches, velocities, and duration. Specifically, we used 2200 examples spanning 88 pitches from 21 to 108, velocities in \{25, 50, 75, 100, 127\}, and duration in \{120, 240, 480, 960, 1920\} ticks.

All the MIDI files were then processed with ARIA, CLaMP3 C2, and musif in order to generate feature representations. The only exception is the pitch axis, for which we did not include a handcrafted baseline, since pitch itself is already a conventional symbolic feature and such a comparison would have been trivial. The statistics of the datasets used in this work are shown in Table~\ref{tab:datasets}.

\begin{table}
	\centering
	\small
	\caption{Datasets used in the experiments after filtering out outliers in respect to the target label.}
	\label{tab:datasets}
    \resizebox{\linewidth}{!}{
	\begin{tabular}{llllr}
		\toprule
		Dataset         & Task             & Group unit  & Groups & Data Size \\
		\midrule
		ASAP            & chronology       & composer    & 10     & 70   \\
		EWLD            & chronology       & composer    & 51     & 301  \\
		music21         & chronology       & composer    & 8      & 60   \\
		VGMIDI          & valence, arousal & game        & 13     & 200  \\
		Synthetic pitch & pitch            & pitch class & 88     & 2200 \\
		\bottomrule
	\end{tabular}
    }
\end{table}

\subsection{Proposed framework}\label{sec:anchor-based}

\begin{figure}[tbp]
    \centering
    \includegraphics[width=0.95\linewidth]{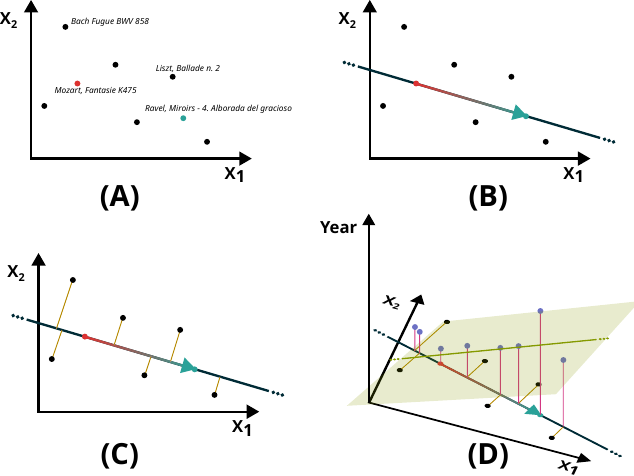}
    \caption{Sketch of the proposed projection-based methodology: (A) two samples, MIDI files in this example, are selected as anchors in the embedding space $\{X_1, X_2\}$; (B) a direction is defined using the anchors; (C) the other points are projected onto this direction, obtaining a coordinate; finally, (D) a linear regression is applied to map the projection coordinate into the final target space (in this example, the year).}
    \label{fig:overall}
\end{figure}

All tasks shared the same downstream formulation shown in Fig.~\ref{fig:overall}. Starting from a music representation (musif's features or embeddings), we optionally transformed the feature space and selected anchors from the training fold. We then constructed a one-dimensional musical axis based on the selected anchors and projected the samples from the test fold on that one-dimensional axis using standard cosine similarity. Finally, we fitted a linear regressor on the resulting coordinate to map the one-dimensional axis value to the space of the target label. This design treated each target as an ordered continuum rather than as a categorical label.

Anchors serve to identify representative regions of the target distribution, establishing a directional mapping that preserves the natural ordering of the target variable (e.g., pitch, composition year, valence, arousal). We evaluated four methods for selecting $N$ anchors from the train set and use them for applying the proposed methodology:
\begin{itemize}
    \item \textbf{Deterministic extremes (DE):} Selecting the $N/2$ samples with the lowest target value, and the $N/2$ samples with the highest target value;
    \item \textbf{Random subsample (RS):} Selecting a random subsample of size $N$;
    \item \textbf{Median random subsamples (MRS)} Selecting the union of two random subsamples of size $N/2$ from below and above the median respectively;
    \item \textbf{Percentile medians (PM):} Selecting the median sample from each of $N$ percentile regions. 
\end{itemize}


Note that, in other domains such as NLP, the study of anchor-selection methods is still subject of research~\cite{feuerstein2026recoveringtemporalgeographicsignals}.

The number of anchors was treated as a hyperparameter and searched in \{2, 4, 8, 12, 16, 20, 24, 28, 32\}.

\begin{itemize}
    \item \textbf{Direction-based:} Raw direction from $A$ to $B$ where $A$ and $B$ are the average points of the first and second half of the anchor sample respectively. For N=2, this is equivalent to the direction between the two selected points. The orthogonal projection $t(x)$ is obtained via vectorial product: $t(x) = \frac{(B - A)(x - A)}{||B-A||}$.
    \item \textbf{Regression line:} The line in the embedding space defined by the coefficient vector of a linear regression model fitted on the $N$ anchors. Considering a regression $\hat{y}(x) = w^Tx + b$, where $x$ are the selected anchors and $\hat{y}$ is the estimated target variable, we orthogonally project any other sample $x'$ into $t(x') = \frac{w^Tx'}{||w||}$. For N=2 this and the previous axis definition coincide.
        
\end{itemize}

\subsection{Linear Probe}\label{sec:linear-probe}
As a baseline evaluation for our approach, we considered a classical linear model that maps the embedding space directly into the target variable, without any prior geometrical transformation. However, we experimentally noted that the projection on the direction identified by the regression line returned the same identical results as this classical linear probe.

%
This is algebraically explainable by observing that the projection $t(x') = \frac{w^Tx'}{||w||}$ implies that $||w||t(x') = w^Tx'$. Consequently, the classical linear probe $\hat{y}(x) = w^Tx + b$ corresponds to $\hat{y}(x) =||w||t(x) + b$. In the projection-based formulation, the $||w||$ and $b$ are estimated by the final OLS (Fig.~\ref{fig:overall} (D)). From this perspective, linear regression can be seen as special case of the proposed projection-based framework. As such, in the remaining of the paper, the projection on the regression line can be considered equivalent to a linear probe.

\subsection{Search space and model selection}\label{sec:model-selection}

\begin{table}[]
\caption{List of hyperparameters and evaluated choices for each step of the data processing.}

\label{tab:hyperparams}
\resizebox{\linewidth}{!}{
\begin{tabular}{@{}lll@{}}
\toprule
\textbf{Step}          & \textbf{Options}                                                                                                                 & \textbf{Further hyper-parameters}                                                                                          \\ \midrule
Scaling                & \begin{tabular}[c]{@{}l@{}}Standard scaling\\ Nothing\end{tabular}                                                               &                         ---                                                                                                   \\ \midrule
\begin{tabular}[c]{@{}l@{}}Feature\\reduction\end{tabular}      & \begin{tabular}[c]{@{}l@{}}PCA\\ Variance > 0\\ Nothing\end{tabular}                                          & \begin{tabular}[c]{@{}l@{}}PCA whitening in \{True, False\}\\ PCA explained variance in \{0.8, 0.9, 0.95, 1\}\end{tabular} \\ \midrule
\begin{tabular}[c]{@{}l@{}}Anchor\\Selection\end{tabular}       & \begin{tabular}[c]{@{}l@{}}DE\\ RS\\ MRS\\ PM\end{tabular} & N in \{2, 4, 8, 12, 16, 20, 24, 28, 32\}                                                                                   \\ \midrule
\begin{tabular}[c]{@{}l@{}}Feature\\Transformation\end{tabular} & \begin{tabular}[c]{@{}l@{}}PLS\\ LDA\\ Nothing\end{tabular}                                                                      & PLS scaling in \{True, False\}                                                                                             \\ \midrule
Projection             & \begin{tabular}[c]{@{}l@{}}Regression line\\ Direction-based\end{tabular}                                                        &                    ---                                                                                                        \\ \midrule
Mapping                & Ordinary Least Squares                                                                                                           &                    ---                                                                                                        \\ \bottomrule
\end{tabular}
}
\end{table}


Feature scaling, variance threshold, and PCA, being unsupervised, can be easily tuned on large datasets, and they were fitted using all the available train data at each cross-validation iteration. On the contrary, LDA, PLS, projection, and OLS were fitted in a few-shot approach, thus relying only on the selected anchors.

We used 5-fold cross-validation during the grid search in order to control for overfitting, which is critical in a few-shot scenario. We selected models by the average Spearman correlation across folds, since the primary goal was to recover the correct ordering along each musical axis. When several configurations fell within 0.02 of the best validation Spearman, we retained the one with the smallest anchor set. This rule favored parsimonious axes whenever larger anchor budgets did not yield a clear gain. Final scores were computed from out-of-fold predictions and reported as Spearman correlation, $R^2$, and $L_1$ error, each with 95\% confidence intervals. Before model fitting, target outliers were removed with an interquartile-range rule using a factor of 1.5. The outlier removal only modified the EWLD dataset, which contained primarily music from the 20th century, except for a few samples from the late 19th century.


\section{\uppercase{Experimental Results}}\label{sec:experimental-results}

\begin{figure}
	\centering
	\def\pvrpanel#1#2{\includegraphics[width=0.86\linewidth,
		trim=0bp #2 0bp 26.4bp,clip]{figs/#1.png}}
	\pvrpanel{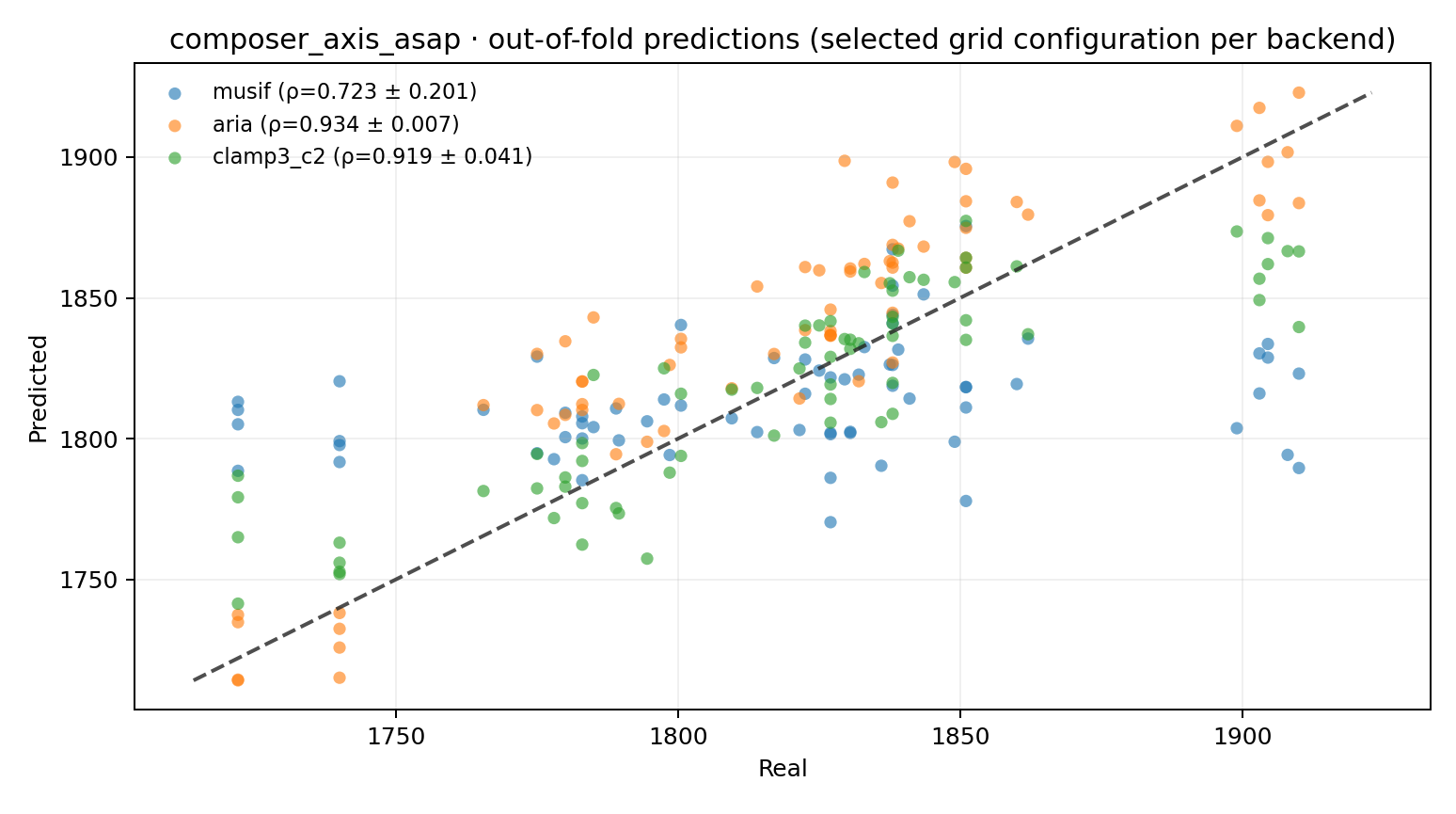}{0bp}\\
	\pvrpanel{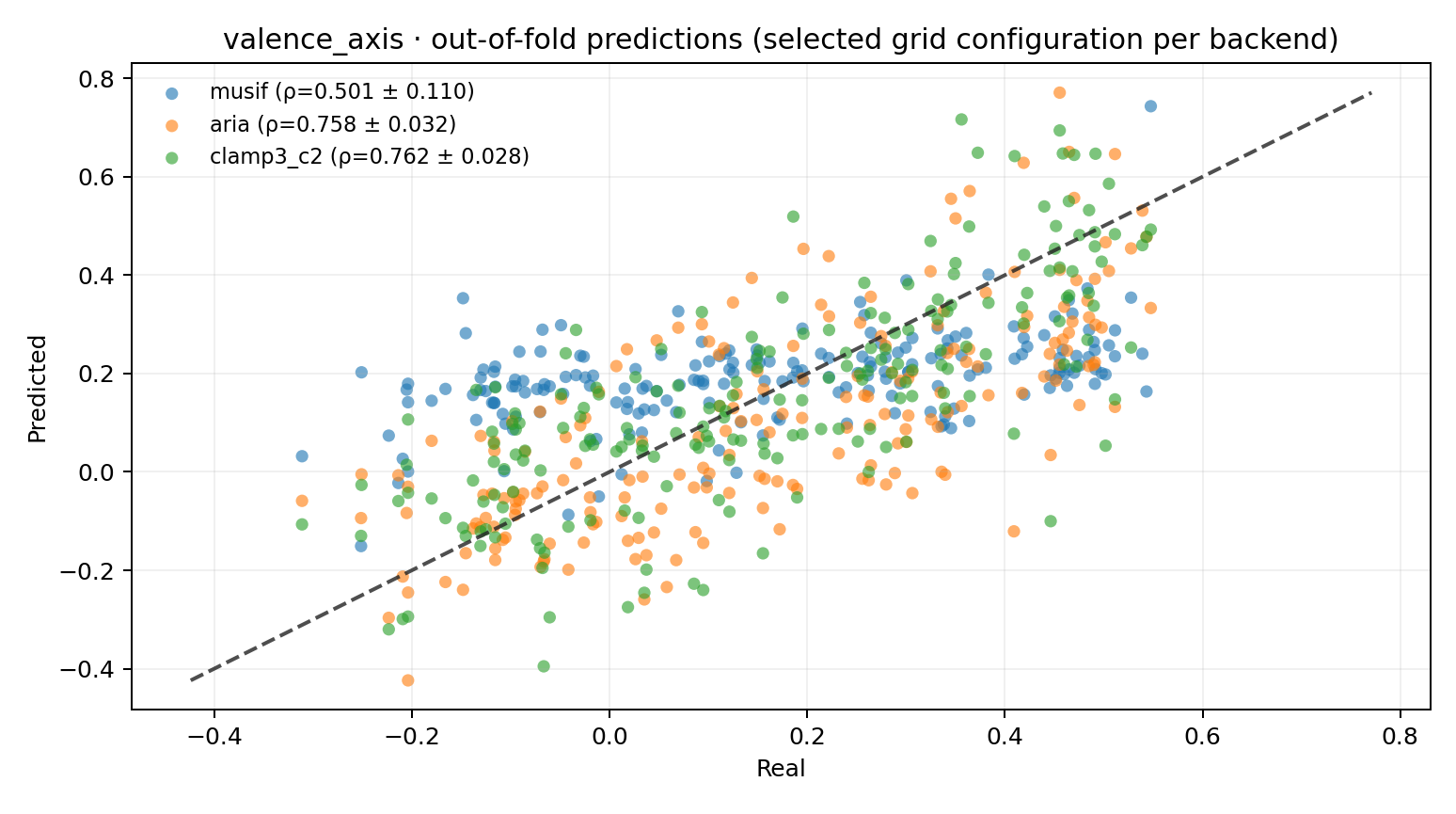}{0bp}\\
	\pvrpanel{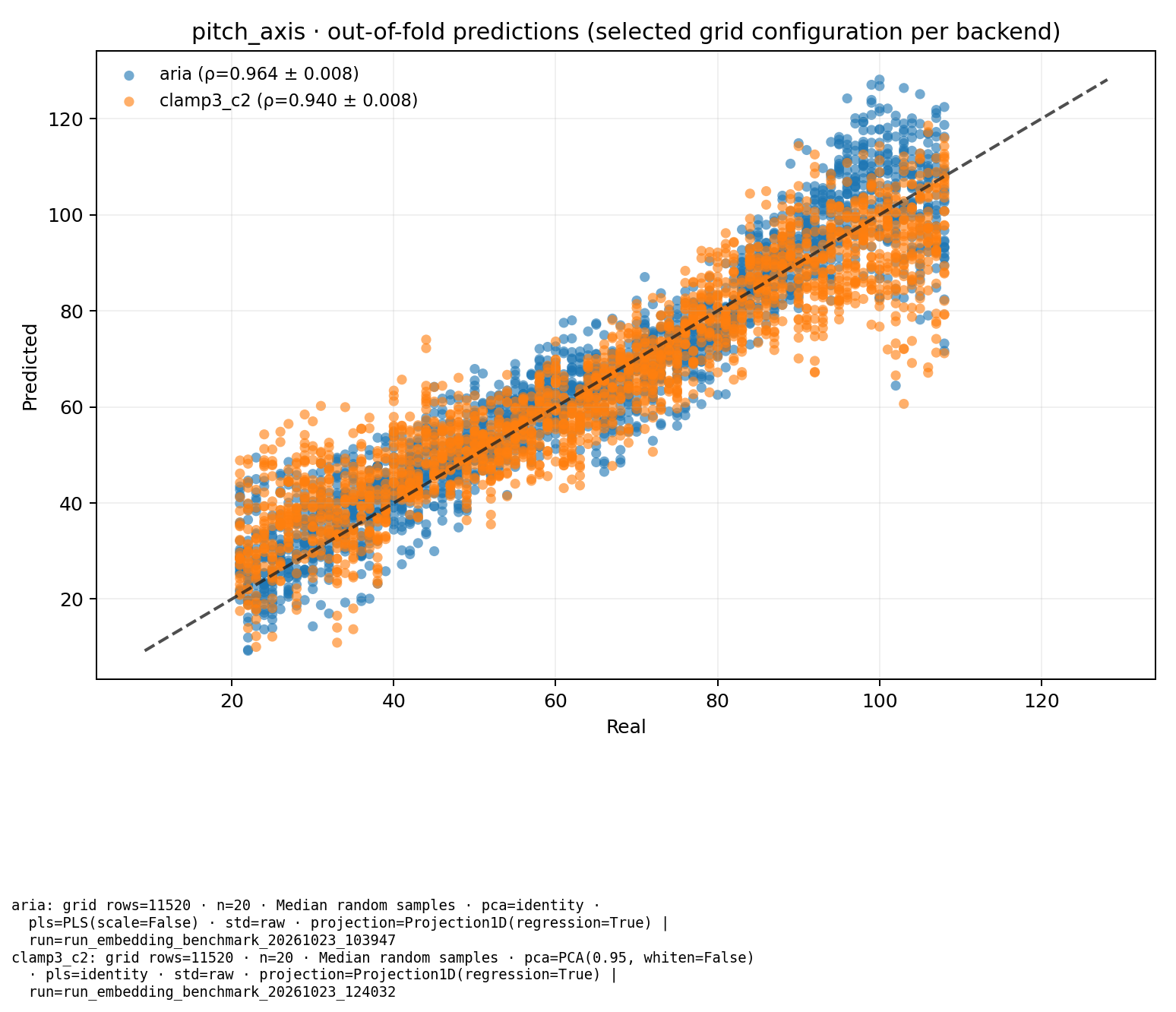}{130.8bp}
	\caption{Predicted-versus-observed comparisons of musif, ARIA, and CLaMP3 C2 representations. ASAP chronology (top), VGMIDI valence (center), and MIDI pitch (bottom). Predictions were collected across the 5 folds of the cross-validation procedure; colors and legend distinguish the three representations. The dashed line represents optimal agreement. Note that crosses and dots may overlap.}
	\label{fig:predicted-vs-real}
\end{figure}

\begin{figure*}[h]
	\centering
	\def\panelw{0.45\linewidth}                      
	\def\axisw{\dimexpr\panelw*35/342\relax}          
	\def\plotw{\dimexpr\panelw*307/342\relax}         
	\def\panelh{\dimexpr\panelw*861/1710\relax}       
	\def\rowname#1{\raisebox{0.5\panelh}[\panelh][0pt]{%
		\parbox[c][\panelh][c]{12pt}{\rotatebox[origin=c]{90}{\small #1}}}}
	\def\paneltitle#1{\makebox[\plotw][c]{#1}}
	\begin{tabular}{@{}c@{\hspace{4pt}}c@{\hspace{10pt}}c@{}}
		& \paneltitle{ARIA} & \paneltitle{CLaMP3 C2} \\[4pt]
		\rowname{ASAP chronology} &
		\includegraphics[width=\panelw]{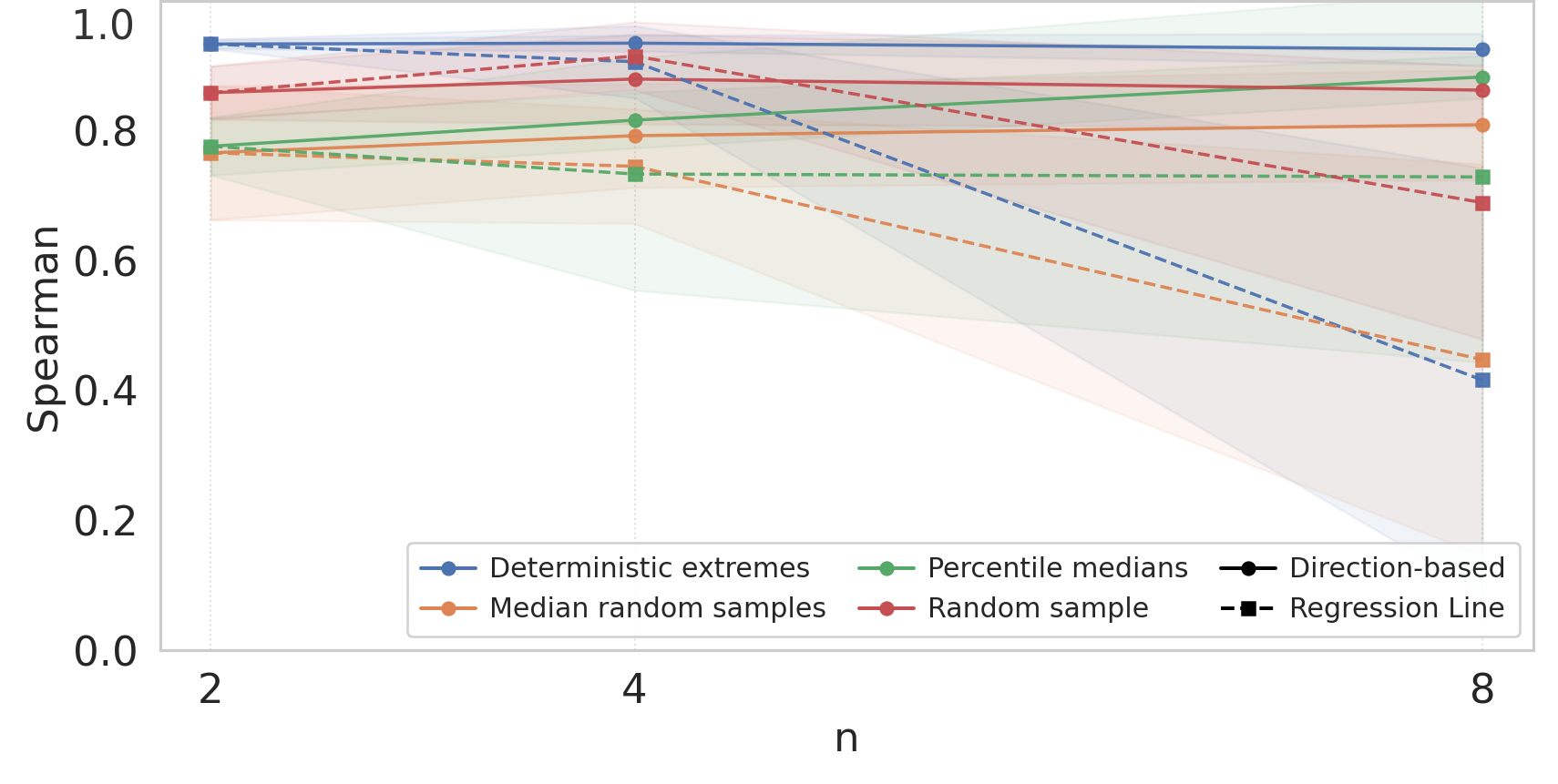} &
		\makebox[\panelw][l]{\hspace*{\axisw}%
			\includegraphics[width=\plotw,trim=70bp 0bp 0bp 0bp,clip]{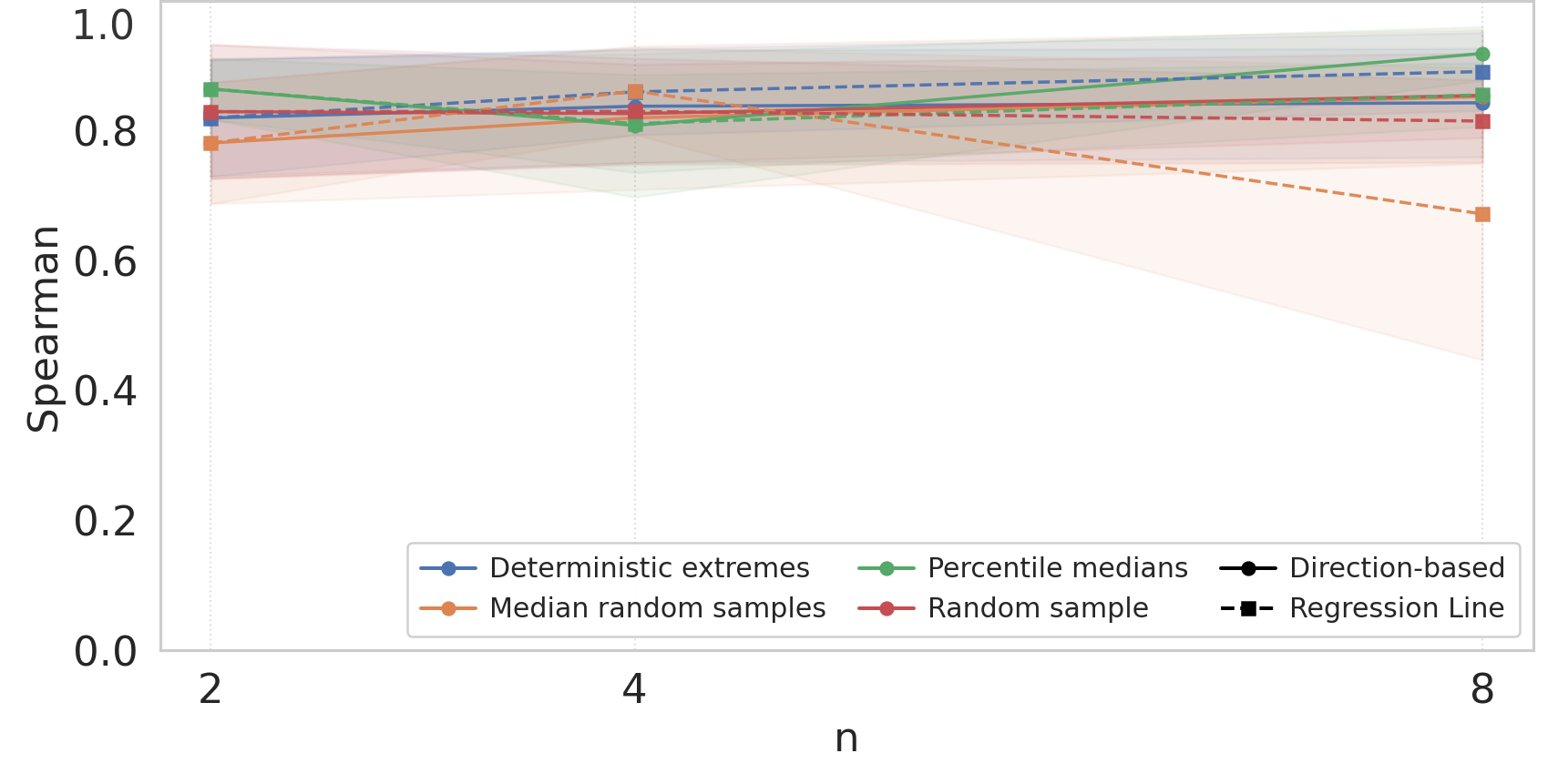}} \\[4pt]
		\rowname{VGMIDI valence} &
		\includegraphics[width=\panelw]{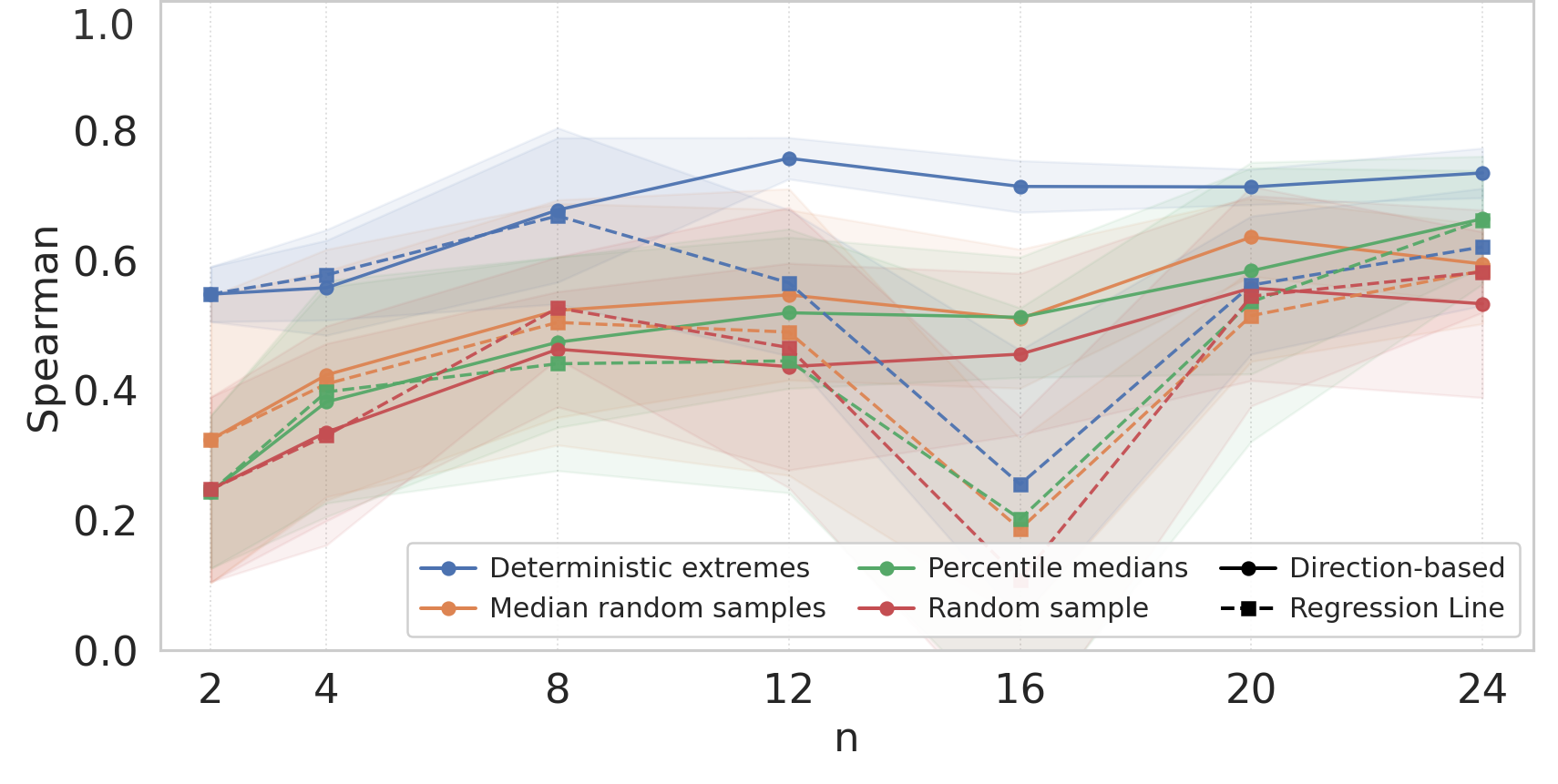} &
		\makebox[\panelw][l]{\hspace*{\axisw}%
			\includegraphics[width=\plotw,trim=70bp 0bp 0bp 0bp,clip]{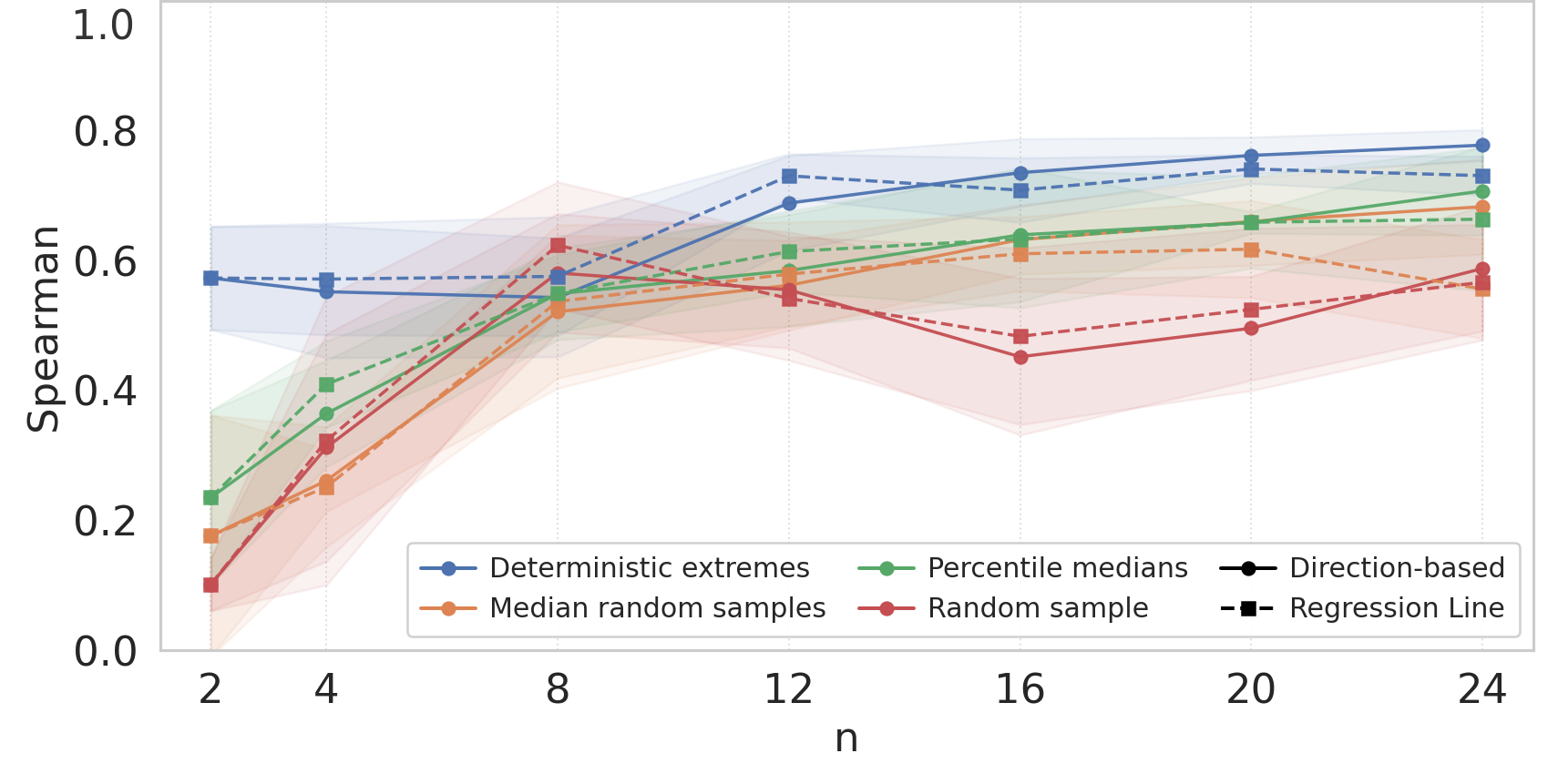}} \\[4pt]
		\rowname{Synthetic pitch} &
		\includegraphics[width=\panelw]{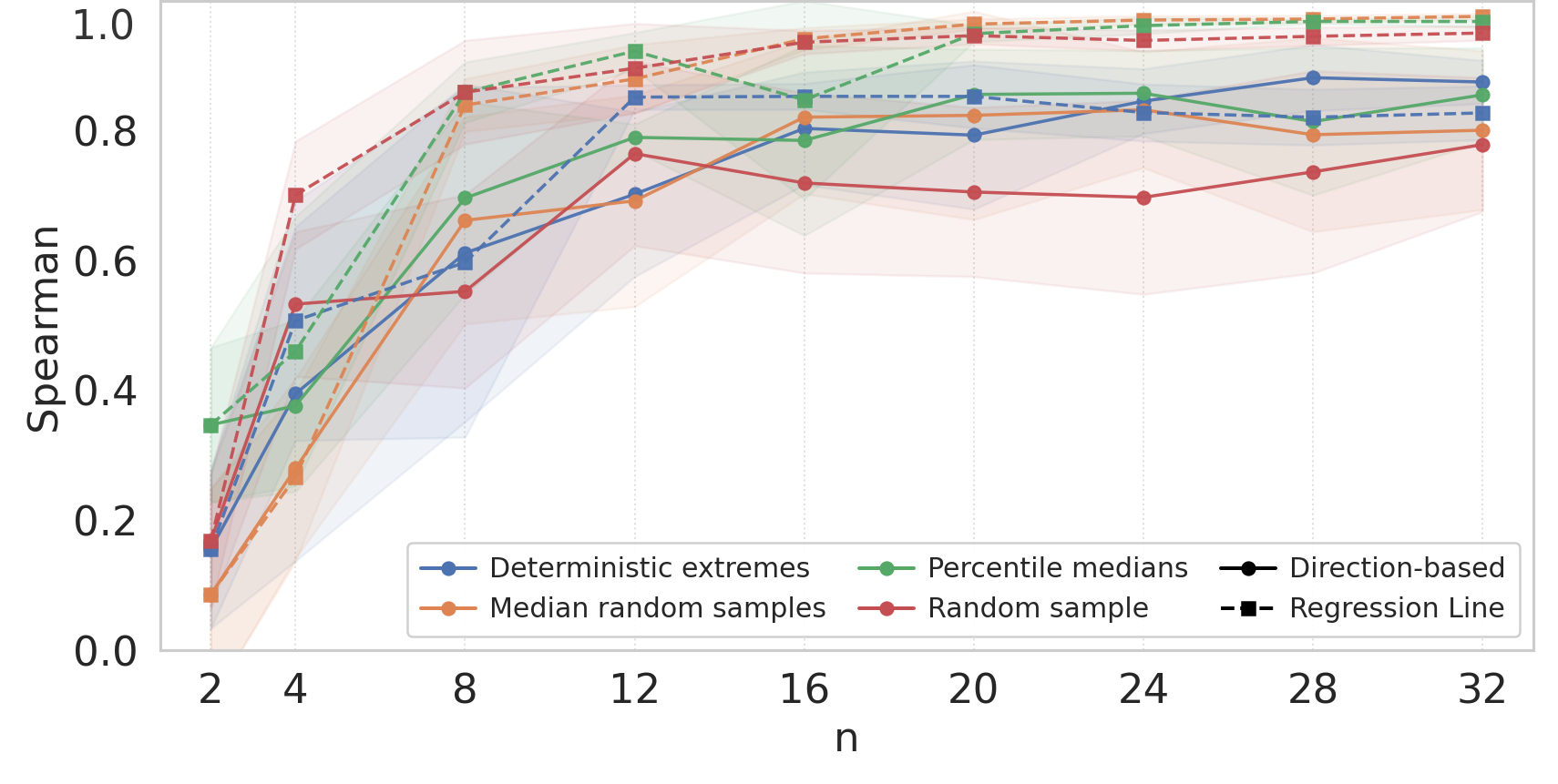} &
		\makebox[\panelw][l]{\hspace*{\axisw}%
			\includegraphics[width=\plotw,trim=70bp 0bp 0bp 0bp,clip]{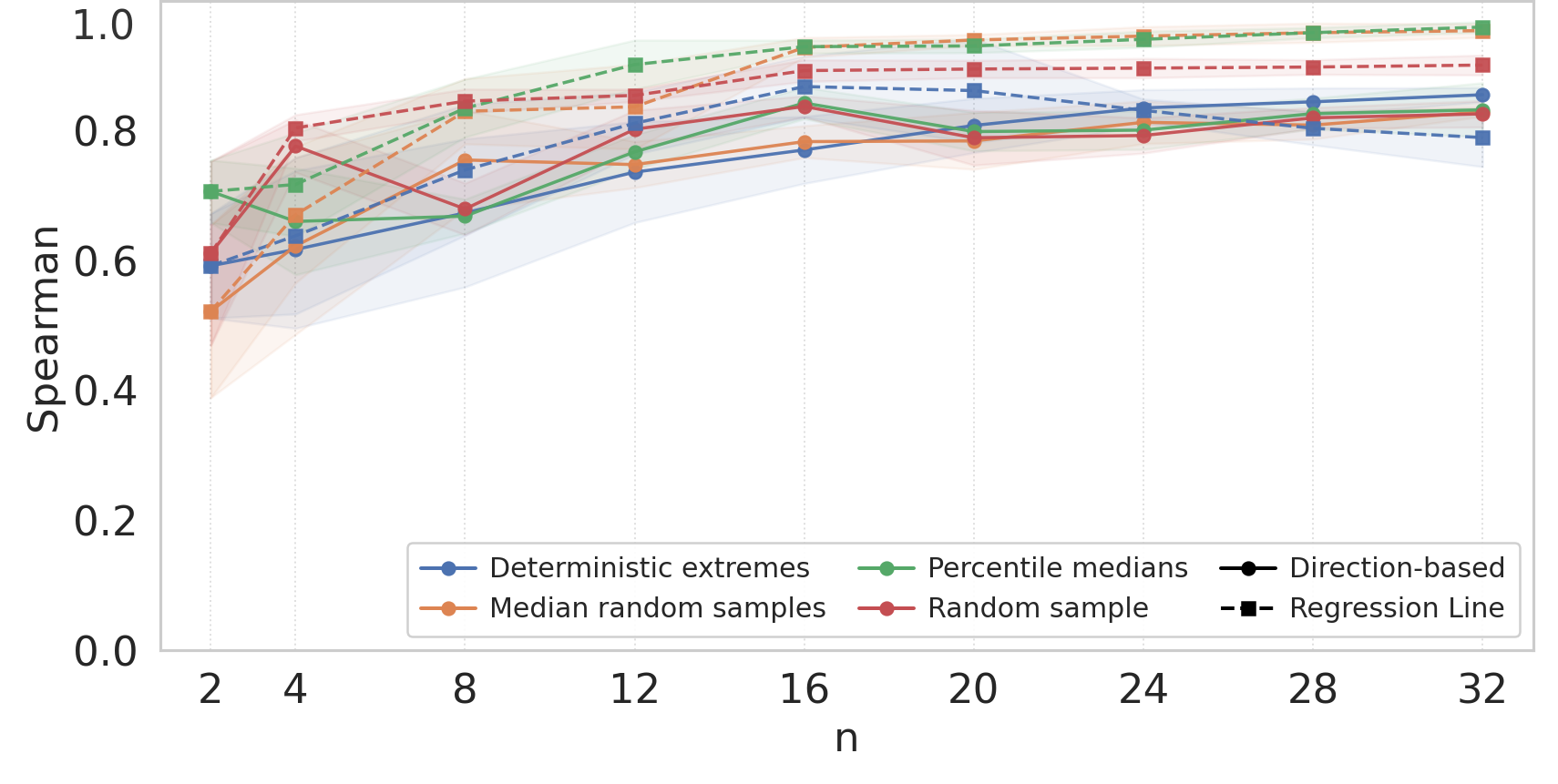}}
	\end{tabular}
	\caption{Anchor-set selection sweeps by representation. Colors identify anchor-selection methods; solid lines show direction-based evaluation and dashed lines regression-line evaluation. Shading indicates 95\% confidence intervals.}
	\label{fig:n-sweep}
\end{figure*}

Table~\ref{tab:best-pipelines} shows the structure of the best pipelines according to the grid-search, while Table~\ref{tab:main-results} shows the best results achieved in each task. For each winning pipeline, we show the average for Spearman coefficients, $R^2$ and $L_1$ distance, with 95\% confidence errors across folds.

\begin{table*}[h!]
	\centering
    	\footnotesize
	\caption{Structure of the best pipelines identified by grid-search. Bold highlights the axis definition of the best method per each dataset/task.}
	\label{tab:best-pipelines}
\begin{tabular}{@{}lll@{}}

\toprule

\textbf{Dataset}                  & \textbf{Representation}  & \textbf{Best pipeline}                                                                                                            \\ \midrule
\multirow{3}{*}{ASAP} & musif & \begin{tabular}[c]{@{}l@{}}Standard scaling; PCA full w/o whiten; PLS (no scaling);\\ PM (N = 8); Direction-based\end{tabular} \\ \cmidrule(l){2-3}
& ARIA & \begin{tabular}[c]{@{}l@{}}No scaling; PCA 0.8 w/o whiten; no transform;\\ DE (N = 2); \textbf{Direction-based}\end{tabular} \\ \cmidrule(l){2-3}
& CLaMP3 C2 & \begin{tabular}[c]{@{}l@{}}No scaling; PCA 0.8 w/o whiten; no transform;\\ PM (N = 8); Direction-based\end{tabular} \\ \midrule
\multirow{3}{*}{EWLD} & musif & \begin{tabular}[c]{@{}l@{}}No scaling; no reduction; LDA;\\ DE (N = 16); Regression line\end{tabular} \\ \cmidrule(l){2-3}
& ARIA & \begin{tabular}[c]{@{}l@{}}Standard scaling; no reduction; LDA;\\ Random sample (N = 32); \textbf{Direction-based}\end{tabular} \\ \cmidrule(l){2-3}
& CLaMP3 C2 & \begin{tabular}[c]{@{}l@{}}Standard scaling; PCA 0.95 w/o whiten; no transform;\\ PM (N = 28); Direction-based\end{tabular} \\ \midrule
\multirow{3}{*}{music21} & musif & \begin{tabular}[c]{@{}l@{}}Standard scaling; PCA 0.8 w/o whiten; PLS (no scaling);\\ DE (N = 2); Direction-based\end{tabular} \\ \cmidrule(l){2-3}
& ARIA & \begin{tabular}[c]{@{}l@{}}No scaling; PCA 0.8 + whiten; no transform;\\ PM (N = 4); \textbf{Direction-based}\end{tabular} \\ \cmidrule(l){2-3}
& CLaMP3 C2 & \begin{tabular}[c]{@{}l@{}}Standard scaling; PCA 0.9 w/o whiten; PLS (no scaling);\\ DE (N = 2); Direction-based\end{tabular} \\ \midrule
\multirow{6}{*}{VGMIDI} & musif (valence) & \begin{tabular}[c]{@{}l@{}}Standard scaling; PCA full w/o whiten; PLS (no scaling);\\ DE (N = 20); Direction-based\end{tabular} \\ \cmidrule(l){2-3}
& ARIA (valence) & \begin{tabular}[c]{@{}l@{}}Standard scaling; PCA 0.8 + whiten; PLS (no scaling);\\ DE (N = 12); Direction-based\end{tabular} \\ \cmidrule(l){2-3}
& CLaMP3 C2 (valence) & \begin{tabular}[c]{@{}l@{}}No scaling; PCA 0.8 w/o whiten; PLS (no scaling);\\ DE (N = 20); \textbf{Direction-based}\end{tabular} \\ \cmidrule(l){2-3}
& musif (arousal) & \begin{tabular}[c]{@{}l@{}}Standard scaling; PCA full w/o whiten; no transform;\\ DE (N = 16); Regression line\end{tabular} \\ \cmidrule(l){2-3}
& ARIA (arousal) & \begin{tabular}[c]{@{}l@{}}Standard scaling; PCA 0.9 + whiten; no transform;\\ DE (N = 16); \textbf{Direction-based}\end{tabular} \\ \cmidrule(l){2-3}
& CLaMP3 C2 (arousal) & \begin{tabular}[c]{@{}l@{}}No scaling; no reduction; no transform;\\ DE (N = 8); Regression line\end{tabular} \\ \midrule
\multirow{3}{*}{Synthetic pitch} & ARIA & \begin{tabular}[c]{@{}l@{}}No scaling; no reduction; PLS (no scaling);\\ MRS (N = 20); \textbf{Regression line}\end{tabular} \\ \cmidrule(l){2-3}
& CLaMP3 C2 & \begin{tabular}[c]{@{}l@{}}No scaling; PCA 0.95 w/o whiten; no transform;\\ MRS (N = 20); Regression line\end{tabular} \\ \bottomrule
\end{tabular}
\end{table*}

\begin{table*}[t]
	\centering
\caption{Main results. We report mean $\pm$ 95\% confidence interval across 5-fold cross-validation. No handcrafted pitch baseline is reported because it would reduce to an almost direct encoding of the target. The musif pitch row is a near-direct feature/control, not a competitive handcrafted baseline.}
	\label{tab:main-results}
    \footnotesize
\begin{tabular}{@{}llccc@{}}
\toprule
Task / dataset                        & Representation   & Spearman        & $R^2$               & $L_1$                \\ \midrule

\multirow{3}{*}{Chronology / ASAP}
& musif baseline
& \MeanCI{\ChronASAPMusifSpearmanMean}{\ChronASAPMusifSpearmanCI}
& \MeanCI{\ChronASAPMusifRtwoMean}{\ChronASAPMusifRtwoCI}
& \MeanCI{\ChronASAPMusifLOneMean}{\ChronASAPMusifLOneCI} \\
& ARIA embeddings
& \bf{\MeanCI{\ChronASAPARIASpearmanMean}{\ChronASAPARIASpearmanCI}}
& \MeanCI{\ChronASAPARIARtwoMean}{\ChronASAPARIARtwoCI}
& \MeanCI{\ChronASAPARIALOneMean}{\ChronASAPARIALOneCI} \\
& CLaMP3 C2 embeddings
& \MeanCI{\ChronASAPClampSpearmanMean}{\ChronASAPClampSpearmanCI}
& \bf{\MeanCI{\ChronASAPClampRtwoMean}{\ChronASAPClampRtwoCI}}
& \bf{\MeanCI{\ChronASAPClampLOneMean}{\ChronASAPClampLOneCI}} \\ \midrule
\multirow{3}{*}{Chronology / EWLD}
& musif baseline
& \MeanCI{\ChronEWLDMusifSpearmanMean}{\ChronEWLDMusifSpearmanCI}
& \MeanCI{\ChronEWLDMusifRtwoMean}{\ChronEWLDMusifRtwoCI}
& \MeanCI{\ChronEWLDMusifLOneMean}{\ChronEWLDMusifLOneCI} \\
& ARIA embeddings
& \MeanCI{\ChronEWLDARIASpearmanMean}{\ChronEWLDARIASpearmanCI}
& \MeanCI{\ChronEWLDARIARtwoMean}{\ChronEWLDARIARtwoCI}
& \MeanCI{\ChronEWLDARIALOneMean}{\ChronEWLDARIALOneCI} \\
& CLaMP3 C2 embeddings
& \bf{\MeanCI{\ChronEWLDClampSpearmanMean}{\ChronEWLDClampSpearmanCI}}
& \bf{\MeanCI{\ChronEWLDClampRtwoMean}{\ChronEWLDClampRtwoCI}}
& \bf{\MeanCI{\ChronEWLDClampLOneMean}{\ChronEWLDClampLOneCI}} \\ \midrule
\multirow{3}{*}{Chronology / music21}
& musif baseline
& \MeanCI{\ChronMusicMusifSpearmanMean}{\ChronMusicMusifSpearmanCI}
& \MeanCI{\ChronMusicMusifRtwoMean}{\ChronMusicMusifRtwoCI}
& \MeanCI{\ChronMusicMusifLOneMean}{\ChronMusicMusifLOneCI} \\
& ARIA embeddings
& \bf{\MeanCI{\ChronMusicARIASpearmanMean}{\ChronMusicARIASpearmanCI}}
& \bf{\MeanCI{\ChronMusicARIARtwoMean}{\ChronMusicARIARtwoCI}}
& \bf{\MeanCI{\ChronMusicARIALOneMean}{\ChronMusicARIALOneCI}} \\
& CLaMP3 C2 embeddings
& \MeanCI{\ChronMusicClampSpearmanMean}{\ChronMusicClampSpearmanCI}
& \MeanCI{\ChronMusicClampRtwoMean}{\ChronMusicClampRtwoCI}
& \MeanCI{\ChronMusicClampLOneMean}{\ChronMusicClampLOneCI} \\ \midrule
\multirow{3}{*}{Valence / VGMIDI}
& musif baseline
& \MeanCI{\ValVGMIDIMusifSpearmanMean}{\ValVGMIDIMusifSpearmanCI}
& \MeanCI{\ValVGMIDIMusifRtwoMean}{\ValVGMIDIMusifRtwoCI}
& \MeanCI{\ValVGMIDIMusifLOneMean}{\ValVGMIDIMusifLOneCI} \\
& ARIA embeddings
& \MeanCI{\ValVGMIDIARIASpearmanMean}{\ValVGMIDIARIASpearmanCI}
& \MeanCI{\ValVGMIDIARIARtwoMean}{\ValVGMIDIARIARtwoCI}
& \MeanCI{\ValVGMIDIARIALOneMean}{\ValVGMIDIARIALOneCI} \\
& CLaMP3 C2 embeddings
& \bf{\MeanCI{\ValVGMIDIClampSpearmanMean}{\ValVGMIDIClampSpearmanCI}}
& \bf{\MeanCI{\ValVGMIDIClampRtwoMean}{\ValVGMIDIClampRtwoCI}}
& \bf{\MeanCI{\ValVGMIDIClampLOneMean}{\ValVGMIDIClampLOneCI}} \\ \midrule
\multirow{3}{*}{Arousal / VGMIDI}
& musif baseline
& \MeanCI{\AroVGMIDIMusifSpearmanMean}{\AroVGMIDIMusifSpearmanCI}
& \MeanCI{\AroVGMIDIMusifRtwoMean}{\AroVGMIDIMusifRtwoCI}
& \MeanCI{\AroVGMIDIMusifLOneMean}{\AroVGMIDIMusifLOneCI} \\
& ARIA embeddings
& \bf{\MeanCI{\AroVGMIDIARIASpearmanMean}{\AroVGMIDIARIASpearmanCI}}
& \MeanCI{\AroVGMIDIARIARtwoMean}{\AroVGMIDIARIARtwoCI}
& \bf{\MeanCI{\AroVGMIDIARIALOneMean}{\AroVGMIDIARIALOneCI}} \\
& CLaMP3 C2 embeddings
& \MeanCI{\AroVGMIDIClampSpearmanMean}{\AroVGMIDIClampSpearmanCI}
& \bf{\MeanCI{\AroVGMIDIClampRtwoMean}{\AroVGMIDIClampRtwoCI}}
& \MeanCI{\AroVGMIDIClampLOneMean}{\AroVGMIDIClampLOneCI} \\ \midrule
\multirow{3}{*}{Pitch / synthetic}
& ARIA embeddings
& \bf{\MeanCI{\PitchSynthARIASpearmanMean}{\PitchSynthARIASpearmanCI}}
& \bf{\MeanCI{\PitchSynthARIARtwoMean}{\PitchSynthARIARtwoCI}}
& \bf{\MeanCI{\PitchSynthARIALOneMean}{\PitchSynthARIALOneCI}} \\
& CLaMP3 C2 embeddings
& \MeanCI{\PitchSynthClampSpearmanMean}{\PitchSynthClampSpearmanCI}
& \MeanCI{\PitchSynthClampRtwoMean}{\PitchSynthClampRtwoCI}
& \MeanCI{\PitchSynthClampLOneMean}{\PitchSynthClampLOneCI} \\

\bottomrule
\end{tabular}%
\end{table*}

\paragraph*{Composer chronology}

On ASAP, the LLM embedding spaces clearly outperformed the handcrafted baseline. The gain is large with Spearman rising from \ChronASAPMusifSpearmanMean~to \ChronASAPARIASpearmanMean. Visualizations of the best pipeline results on the ASAP dataset are in Fig.~\ref{fig:predicted-vs-real} top Fig.~\ref{fig:n-sweep} top.

On EWLD, the contrast between representation families was weak, and both results remained modest. We attribute the bad performance on EWLD to the pre-training of the LLM embeddings, for which this dataset consisting of popular music lead sheets (melody lines + chords) is out-of-distribution.

On music21, embeddings gave the stronger result, improving Spearman from \ChronMusicMusifSpearmanMean{} to \ChronMusicARIASpearmanMean.

Across the aggregate composer-chronology comparison (427 pieces), Spearman was 0.581 $\pm$ 0.055 for musif, 0.677 $\pm$ 0.042 for ARIA, and 0.635 $\pm$ 0.059 for CLaMP3 C2.

\paragraph*{Valence and arousal}
On VGMIDI, embeddings improved both affective tasks. For valence, Spearman increased from \ValVGMIDIMusifSpearmanMean{} to \ValVGMIDIARIASpearmanMean. For arousal, it increased from \AroVGMIDIMusifSpearmanMean{} to \AroVGMIDIARIASpearmanMean. Visualizations for valence are shown in Fig.~\ref{fig:predicted-vs-real} and \ref{fig:n-sweep} middle.


\paragraph*{Pitch}
On the synthetic pitch task, LLM embeddings supported near-ceiling recovery of the target ordering -- see Fig.~\ref{fig:predicted-vs-real} and Fig.~\ref{fig:n-sweep} bottom. The key result is that Spearman reached \PitchSynthARIASpearmanMean, which indicates that pitch is strongly organized in the learned space. In our preliminary analysis, we also noted that $L_1$ is smaller for most common notes, highlighting the importance of model training.

\section{\uppercase{Conclusions}}
The selected pipelines reveal a consistent pattern. For valence, arousal, ASAP chronology, and music21 chronology, the embedding models most often relied on a direction-based axis while the handcrafted baselines, by contrast, tended to prefer the projection over the regression line, which is algebraically equivalent to the standard linear probe. EWLD was the main exception, and we argue that the poor performances of our method must be attributed to the lack of generalization abilities of LLM embeddings and traditional features to new repertoires. For pitch regression, instead, the DE method causes a small Spearman coefficient decrease (-0.04).


The experiments show that pretrained symbolic-music embeddings can support musically meaningful one-dimensional axes with little supervision. Across chronology, valence, and arousal, the LLM representation generally improved rank recovery and reduced absolute error relative to handcrafted descriptors, while also favoring simpler anchor configurations.



\section*{Acknowledgements}
This work has been funded by the European Union (Horizon Programme for Research and Innovation 2021-2027, ERC Advanced Grant ``The Italian Lauda: Disseminating Poetry and Concepts Through Melody (12th-16th century)'', acronym LAUDARE, project no. 101054750). The views and opinions expressed are, however, only those of the author and do not necessarily reflect those of the European Union or the European Research Council. Neither the European Union nor the awarding authority can be held responsible for such matters.

\bibliographystyle{apalike}
\bibliography{bibliography,zotero_federico}

\balance

\end{document}